\documentclass[runningheads,orivec]{llncs}

\usepackage[T1]{fontenc}
\usepackage{booktabs}
\usepackage{placeins}
\usepackage{tabularx}
\usepackage{listings}
\usepackage{xspace}
\usepackage{mathtools}
\usepackage{amssymb}
\usepackage{tikz}
\usetikzlibrary{arrows,automata,positioning,shapes,calc,arrows.meta,shapes.geometric}
\usetikzlibrary{fit,patterns}
\usepackage{pgfplots}
\pgfplotsset{compat=1.18}
\usepackage{xcolor}
\usepackage{stmaryrd}
\SetSymbolFont{stmry}{bold}{U}{stmry}{m}{n}
\usepackage{mathpartir}
\usepackage{algorithm}
\usepackage[noend]{algpseudocode}
\usepackage[inline]{enumitem}
\usepackage{xstring}
\usepackage[group-separator={,},group-minimum-digits=4]{siunitx}
\usepackage[hidelinks]{hyperref}
\hypersetup{pdftitle={Proteus: A WebAssembly Analyzer Proved Sound Against Its Own Control-Flow Graph}}
\author{Ryan Williams}
\authorrunning{Ryan Williams}
\institute{Northeastern University, Boston, MA, USA\\
\email{williams.ry@northeastern.edu}}
\hypersetup{pdfauthor={Ryan Williams}, pdfsubject={WebAssembly abstract interpretation in Lean 4}}

\newcommand{\availabilitystatement}{%
The project documentation describes the analyzer, proof scope, and
evaluation at \url{https://williamsryan.github.io/Proteus/}. The evaluation
records the benchmark manifests and the source revisions used for the
experiments. The containment experiment has its own pinned source revision
and runner. A versioned research artifact is planned.}
\newcommand{\printreferences}{\begin{thebibliography}{10}
\providecommand{\url}[1]{\texttt{#1}}
\providecommand{\urlprefix}{URL }
\providecommand{\doi}[1]{https://doi.org/#1}

\bibitem{besson2009certified}
Besson, F., Cachera, D., Jensen, T., Pichardie, D.: Certified static analysis
  by abstract interpretation. In: Foundations of Security Analysis and Design V
  (FOSAD). Lecture Notes in Computer Science, vol.~5705, pp. 223--257. Springer
  (2009). \doi{10.1007/978-3-642-03829-7_8}

\bibitem{blazy2013formal}
Blazy, S., Laporte, V., Maroneze, A., Pichardie, D.: Formal verification of a
  {C} value analysis based on abstract interpretation. In: Static Analysis
  Symposium (SAS). Lecture Notes in Computer Science, vol.~7935, pp. 324--344.
  Springer (2013). \doi{10.1007/978-3-642-38856-9_18}

\bibitem{bodin2015certified}
Bodin, M., Jensen, T., Schmitt, A.: Certified abstract interpretation with
  pretty-big-step semantics. In: Certified Programs and Proofs (CPP). pp.
  29--40. ACM (2015). \doi{10.1145/2676724.2693174}

\bibitem{wasm-tool-2}
Brito, T., Lopes, P., Santos, N., Santos, J.F.: Wasmati: An efficient static
  vulnerability scanner for {WebAssembly}. Computers \& Security  \textbf{118},
   102745 (2022). \doi{10.1016/j.cose.2022.102745}

\bibitem{cachera2010certified}
Cachera, D., Pichardie, D.: A certified denotational abstract interpreter. In:
  Interactive Theorem Proving (ITP). Lecture Notes in Computer Science,
  vol.~6172, pp. 9--24. Springer (2010). \doi{10.1007/978-3-642-14052-5_3}

\bibitem{darais2016constructive}
Darais, D., Van~Horn, D.: Constructive {G}alois connections: Taming the
  {G}alois connection framework for mechanized metatheory. In: International
  Conference on Functional Programming (ICFP). pp. 311--324. ACM (2016).
  \doi{10.1145/2951913.2951934}

\bibitem{wasm-semantics-1}
Haas, A., Rossberg, A., Schuff, D.L., Titzer, B.L., Holman, M., Gohman, D.,
  Wagner, L., Zakai, A., Bastien, J.: Bringing the web up to speed with
  {WebAssembly}. In: Proceedings of the 38th ACM SIGPLAN Conference on
  Programming Language Design and Implementation (PLDI). pp. 185--200. ACM
  (2017). \doi{10.1145/3062341.3062363}

\bibitem{jourdan2015formally}
Jourdan, J.H., Laporte, V., Blazy, S., Leroy, X., Pichardie, D.: A
  formally-verified {C} static analyzer. In: Proceedings of the 42nd Annual ACM
  SIGPLAN-SIGACT Symposium on Principles of Programming Languages (POPL). pp.
  247--259. ACM (2015). \doi{10.1145/2676726.2676966}

\bibitem{keidel2018compositional}
Keidel, S., Poulsen, C.B., Erdweg, S.: Compositional soundness proofs of
  abstract interpreters. Proceedings of the ACM on Programming Languages
  \textbf{2}(ICFP),  1--26 (2018). \doi{10.1145/3236767}

\bibitem{wasabi}
Lehmann, D., Pradel, M.: Wasabi: A framework for dynamically analyzing
  {WebAssembly}. In: Proceedings of the Twenty-Fourth International Conference
  on Architectural Support for Programming Languages and Operating Systems
  (ASPLOS). pp. 1045--1058. ACM (2019). \doi{10.1145/3297858.3304068}

\bibitem{leroy2009compcert}
Leroy, X.: Formal verification of a realistic compiler. Communications of the
  ACM  \textbf{52}(7),  107--115 (2009). \doi{10.1145/1538788.1538814}

\bibitem{nipkow2012abstract}
Nipkow, T.: Abstract interpretation of annotated commands. In: Interactive
  Theorem Proving (ITP). Lecture Notes in Computer Science, vol.~7406, pp.
  116--132. Springer (2012). \doi{10.1007/978-3-642-32347-8_9}

\bibitem{pichardie2005interpreteur}
Pichardie, D.: Interpr\'etation abstraite en logique intuitionniste: extraction
  d'analyseurs Java certifi\'es. Ph.D. thesis, Universit\'e de Rennes 1 (2005)

\bibitem{rao2023iriswasm}
Rao, X., Georges, A.L., Legoupil, M., Watt, C., Pichon-Pharabod, J., Gardner,
  P., Birkedal, L.: {Iris-Wasm}: Robust and modular verification of
  {WebAssembly} programs. Proceedings of the ACM on Programming Languages
  \textbf{7}(PLDI),  1096--1120 (2023). \doi{10.1145/3591265}

\bibitem{rossberg2021webassembly}
Rossberg, A.: {WebAssembly} core specification. W3C Recommendation, version 1.0
  (2019), \url{https://www.w3.org/TR/2019/REC-wasm-core-1-20191205/}

\bibitem{wanilla2025}
Scherer, M., Blaabjerg, J.F., Sj{\"o}sten, A., Maffei, M.: Wanilla: Sound
  noninterference analysis for {WebAssembly}. In: Proceedings of the 2025 ACM
  SIGSAC Conference on Computer and Communications Security (CCS). pp.
  126--140. ACM (2025). \doi{10.1145/3719027.3765156}

\bibitem{wappler2024}
Scherer, M., Blaabjerg, J.F., Sj{\"o}sten, A., Solitro, M., Maffei, M.:
  {WAPPLER}: Sound reachability analysis for {WebAssembly}. In: 2024 IEEE 37th
  Computer Security Foundations Symposium (CSF). pp. 249--264. IEEE (2024).
  \doi{10.1109/CSF61375.2024.00025},
  \url{https://www.secpriv.at/wappler/wappler-tr.pdf}

\bibitem{wassail}
Sti{\'e}venart, Q.: Wassail: {WebAssembly} static analyzer and inspection
  library. \url{https://github.com/acieroid/wassail}, accessed 26 October 2026

\bibitem{watt2018mechanising}
Watt, C.: Mechanising and verifying the {WebAssembly} specification. In:
  Proceedings of the 7th ACM SIGPLAN International Conference on Certified
  Programs and Proofs. pp. 53--65. ACM (2018). \doi{10.1145/3176245.3167082}

\bibitem{watt2021wasmcert}
Watt, C., Rao, X., Pichon-Pharabod, J., Bodin, M., Gardner, P.: Two
  mechanisations of {WebAssembly} 1.0. In: Formal Methods (FM 2021). LNCS, vol.
  13047, pp. 61--79. Springer (2021). \doi{10.1007/978-3-030-90870-6_4}

\bibitem{yagi2026chc}
Yagi, A., Sakayori, K., Kobayashi, N.: {CHC}-based automated verification of
  {WebAssembly} programs. arXiv:2607.17220 (2026).
  \doi{10.48550/arXiv.2607.17220}, presented at HCVS 2026

\end{thebibliography}
}

\newcommand{\tool}{\textnormal{\textsc{Proteus}}\xspace}

\providecommand{\Description}[1]{}

\newcommand{\lean}[1]{\StrSubstitute{#1}{_}{\_\allowbreak}[\leantmp]\texttt{\leantmp}}

\newcommand{\leanname}[1]{\hfill\mbox{\upshape\footnotesize[Lean: \lean{#1}]}}
\DeclareTextFontCommand{\texttt}{\ttfamily\upshape}
\newcommand{\tablesetup}{\small\renewcommand{\arraystretch}{1.1}}
\newcommand{\rowgroup}[2]{\multicolumn{#1}{@{}l}{\emph{#2}}\\}
\newcommand{\figfont}{\fontsize{8}{9.6}\selectfont}
\algrenewcommand\algorithmicrequire{\textbf{Input:}}
\algrenewcommand\algorithmicensure{\textbf{Output:}}

\definecolor{halfgray}{gray}{0.5}
\definecolor{deepblue}{rgb}{0,0,0.5}
\definecolor{deepred}{rgb}{0.6,0,0}
\definecolor{deepgreen}{rgb}{0,0.5,0}
\definecolor{highlightorange}{rgb}{0.98, 0.92, 0.8}
\definecolor{brownindices}{rgb}{0.4,0.4,0.1}

\usepackage{tcolorbox}

\tcbset{
  compacttakeaway/.style={
    colback=blue!5!white,
    colframe=blue!50!black,
    fonttitle=\bfseries\small,
    boxrule=0.6pt,
    arc=2pt,
    left=4pt,
    right=4pt,
    top=2pt,
    bottom=2pt,
    boxsep=4pt,
    title={Takeaway},
  }
}

\lstdefinelanguage{WebAssembly}{
  sensitive=true,
  morekeywords=[1]{i32,f32,i64,f64},
  keywordstyle={[1]\color{violet}\bfseries},
  morekeywords=[2]{global,local},
  keywordstyle={[2]\color{teal}\bfseries},
  morekeywords=[3]{module,func,param,result,mut,export,import,memory,data,call,call_indirect,type,get,set,tee,const,sub,load,store,add,eqz,return,if,else,end,br_if,br,block,drop,loop,mul,div_s,div_u,rem_s,rem_u,and,or,xor,shl,shr_s,shr_u,rotl,rotr,eq,ne,lt_s,lt_u,gt_s,gt_u,le_s,le_u,ge_s,ge_u},
  keywordstyle={[3]\color{deepblue}\bfseries},
  comment=[l][\color{deepgreen}]{;;},
  literate={\$}{{\textdollar}}1,
}

\lstdefinestyle{Wasm} {
  language=WebAssembly,
  basicstyle=\linespread{0.95}\ttfamily\footnotesize, 
  basewidth=0.48em,                                   
  breaklines=true,                                    
  postbreak=\mbox{\textcolor{gray}{$\hookrightarrow$\space}},
  columns=fullflexible,
  showstringspaces=false,
  tabsize=2,
  keywordstyle={[1]\color{violet}\bfseries},
  keywordstyle={[2]\color{teal}\bfseries},
  keywordstyle={[5]\color{deepblue}\bfseries},
  commentstyle=\color{deepgreen},
  stringstyle=\color{deepred},
  numbers=left,
  numberstyle=\scriptsize\color{halfgray}\ttfamily,
  firstnumber=1,
  numberfirstline=true,
  numbersep=14.5pt,
  frame=leftline,
  framesep=7pt,
  framerule=0.5pt,
  rulecolor=\color{halfgray},
  xleftmargin=18pt,
  belowskip=\smallskipamount,
  escapeinside={/*@}{@*/}
}

\lstdefinestyle{C} {
  language=C,
  lineskip=0pt,
  aboveskip=0pt,
  belowskip=0pt,
  basicstyle=\linespread{0.95}\ttfamily\footnotesize,
  basewidth=.51em,
  breaklines=true, 
  showstringspaces=false,
  tabsize=2,
  keywordstyle=\bfseries\color{deepblue},
  emphstyle=\color{deepred},
  stringstyle=\color{deepred},
  commentstyle=\color{deepgreen},
  numbers=left,
  numberstyle=\scriptsize\color{halfgray}\ttfamily,
  firstnumber=1,
  numberfirstline=true,
  numbersep=14.5pt,
  frame=leftline,
  framesep=7pt,
  framerule=0.5pt,
  rulecolor=\color{halfgray},
  xleftmargin=18pt,
  belowskip=\smallskipamount,
  escapeinside={/*@}{@*/}
}

\lstdefinestyle{Java} {
  lineskip=0pt,
  aboveskip=0pt,
  belowskip=0pt,
  language=Java,
  basicstyle=\linespread{0.95}\ttfamily\small,
  basewidth=.51em,
  breaklines=false,
  showstringspaces=false,
  tabsize=2,
  keywordstyle=\bfseries\color{deepblue},
  emphstyle=\color{deepred},
  stringstyle=\color{deepred},
  commentstyle=\color{deepgreen},
  numbers=left, 
  numberstyle=\scriptsize\color{halfgray}\ttfamily,
  firstnumber=1,
  numberfirstline=true, 
  numbersep=14.5pt,
  frame=leftline,
  framesep=7pt, 
  framerule=0.5pt,
  rulecolor=\color{halfgray},
  xleftmargin=18pt, 
  belowskip=\smallskipamount,
  escapeinside={(@}{@)}
}

\lstdefinestyle{Python} {
  language=Python,
  lineskip=0pt,
  aboveskip=0pt,
  belowskip=0pt,
  basicstyle=\linespread{0.95}\ttfamily\small,
  basewidth=.51em,
  breaklines=false,
  showstringspaces=false,
  tabsize=4,
  keywordstyle=\bfseries\color{deepblue},
  emphstyle=\color{deepred},
  stringstyle=\color{deepred},
  commentstyle=\color{deepgreen},
  numbers=left,
  numberstyle=\scriptsize\color{halfgray}\ttfamily,
  firstnumber=1,
  numberfirstline=true,
  numbersep=14.5pt,
  frame=leftline,
  framesep=7pt,
  framerule=0.5pt,
  rulecolor=\color{halfgray},
  xleftmargin=18pt,
  belowskip=\smallskipamount,
  escapeinside={/*@}{@*/}
}

\lstdefinelanguage{JSON}{
  morestring=[b]",
  stringstyle=\color{deepred},
  keywords={true,false,null},
  keywordstyle=\color{deepblue}\bfseries,
  comment=[l]{//},
  morecomment=[s]{/*}{*/},
  commentstyle=\color{deepgreen}\ttfamily,
}

\lstdefinestyle{JSON} {
  language=JSON,
  lineskip=0pt,
  aboveskip=0pt,
  belowskip=0pt,
  basicstyle=\linespread{0.95}\ttfamily\footnotesize,
  basewidth=.51em,
  breaklines=true,
  showstringspaces=false,
  tabsize=2,
  numbers=left,
  numberstyle=\scriptsize\color{halfgray}\ttfamily,
  firstnumber=1,
  numberfirstline=true,
  numbersep=14.5pt,
  frame=leftline,
  framesep=7pt,
  framerule=0.5pt,
  rulecolor=\color{halfgray},
  xleftmargin=18pt,
  belowskip=\smallskipamount,
}

\lstdefinestyle{SQL} {
  language=SQL,
  lineskip=0pt,
  aboveskip=0pt,
  belowskip=0pt,
  basicstyle=\linespread{0.95}\ttfamily\small,
  basewidth=.51em,
  breaklines=false,
  showstringspaces=false,
  tabsize=2,
  keywordstyle=\bfseries\color{deepblue},
  emphstyle=\color{deepred},
  stringstyle=\color{deepred},
  commentstyle=\color{deepgreen},
  numbers=left,
  numberstyle=\scriptsize\color{halfgray}\ttfamily,
  firstnumber=1,
  numberfirstline=true,
  numbersep=14.5pt,
  frame=leftline,
  framesep=7pt,
  framerule=0.5pt,
  rulecolor=\color{halfgray},
  xleftmargin=18pt,
  belowskip=\smallskipamount,
  morekeywords={JSONB,SELECT,FROM,WHERE,AND,IN,ORDER,BY,DESC,INSERT,UPDATE,DELETE,CREATE,TABLE,INDEX,VARCHAR,INTEGER,BOOLEAN,TIMESTAMP,PRIMARY,KEY,FOREIGN,REFERENCES},
}

\lstdefinestyle{ASM} {
  language=[x86masm]Assembler,
  lineskip=0pt,
  aboveskip=0pt,
  belowskip=0pt,
  basicstyle=\linespread{0.95}\ttfamily\footnotesize,
  basewidth=.51em,
  breaklines=true,
  showstringspaces=false,
  tabsize=2,
  keywordstyle=\bfseries\color{deepblue},
  emphstyle=\color{deepred},
  stringstyle=\color{deepred},
  commentstyle=\color{deepgreen},
  numbers=left,
  numberstyle=\scriptsize\color{halfgray}\ttfamily,
  firstnumber=1,
  numberfirstline=true,
  numbersep=14.5pt,
  frame=leftline,
  framesep=7pt,
  framerule=0.5pt,
  rulecolor=\color{halfgray},
  xleftmargin=18pt,
  belowskip=\smallskipamount,
  morekeywords={mov,add,sub,mul,div,push,pop,call,ret,jmp,je,jne,jz,jnz,cmp,lea,xor,and,or,not},
}

\lstdefinestyle{General} {
  lineskip=0pt,
  aboveskip=0pt,
  belowskip=0pt,
  basicstyle=\linespread{0.95}\ttfamily\small,
  basewidth=.51em,
  breaklines=false,
  showstringspaces=false,
  tabsize=2,
  keywordstyle=\bfseries\color{deepblue},
  emphstyle=\color{deepred},
  stringstyle=\color{deepred},
  commentstyle=\color{deepgreen},
  numberfirstline=true, 
  belowskip=\smallskipamount,
  escapeinside={(@}{@)}
}

\lstdefinelanguage{JavaScript}[]{Java}{
   morekeywords={var,class,object,function,async,await,undefined,let,form,button,div,number,textarea,const,arrow,import,export,default,from,typeof,instanceof,new,void,delete,switch,case,break,continue,while,do,for,of,try,catch,finally,throw,promise,then} 
} 

\lstdefinestyle{Eclipse}{
  xleftmargin=0pt,
  language=JavaScript,
  basicstyle=\ttfamily\footnotesize,
  stringstyle=\color{sh_string},
  keywordstyle=\color{sh_keyword}\bfseries,
  lineskip=-0.0em,
  commentstyle=\color{sh_comment}\itshape,  
  escapeinside={/*@}{@*/},
  numbersep=5pt,
  captionpos=b,
  xleftmargin=0.4cm,
  xrightmargin=0.5cm,
  morekeywords={invokestatic,invokeinterface,invokevirtual,invokespecial},
}

\definecolor{sh_comment}{rgb}{0.12, 0.38, 0.18}
\definecolor{sh_keyword}{rgb}{0.37, 0.08, 0.25}
\definecolor{sh_string}{rgb}{0.06, 0.10, 0.98}

\def\lstsmallmath{\leavevmode\ifmmode \scriptstyle \else  \fi}
\def\lstsmallmathend{\leavevmode\ifmmode  \else  \fi}

\definecolor{KWColor}{rgb}{0.5,0,0.67}
\definecolor{CommentColor}{rgb}{0.15,0.5,0.15}
\definecolor{lightgrey}{rgb}{0.8,0.8,0.8}

\newcommand{\StructuredPolybenchModules}{120}
\newcommand{\StructuredPolybenchAllFunctions}{7{,}386}
\newcommand{\StructuredPolybenchAllCovered}{7{,}386}
\newcommand{\StructuredPolybenchAllInstructions}{84{,}461}

\newcommand{\StructuredPolybenchAllCoveredWithCall}{5{,}618}

\newcommand{\StructuredPolybenchAllCoveredPercent}{100.0}
\newcommand{\StructuredPolybenchApplicationFunctions}{300}
\newcommand{\StructuredPolybenchApplicationCovered}{300}
\newcommand{\StructuredPolybenchApplicationInstructions}{16{,}361}

\newcommand{\StructuredPolybenchApplicationCoveredWithCall}{244}

\newcommand{\StructuredPolybenchApplicationCoveredPercent}{100.0}

\newcommand{\StructuredPolybenchAllInformativePercent}{5.8}

\newcommand{\StructuredPolybenchAllSingletonPlot}{0.5417}

\newcommand{\StructuredPolybenchAllNarrowedPlot}{5.2411}

\newcommand{\StructuredPolybenchAllFullWordRangePlot}{90.1065}

\newcommand{\StructuredPolybenchAllFloatPlot}{4.1108}

\newcommand{\StructuredPolybenchApplicationInformativePercent}{0.6}

\newcommand{\StructuredPolybenchApplicationSingletonPlot}{0.5509}

\newcommand{\StructuredPolybenchApplicationNarrowedPlot}{0.0075}

\newcommand{\StructuredPolybenchApplicationFullWordRangePlot}{85.4408}

\newcommand{\StructuredPolybenchApplicationFloatPlot}{14.0008}

\newcommand{\StructuredLibsModules}{8}
\newcommand{\StructuredLibsAllFunctions}{615}
\newcommand{\StructuredLibsAllCovered}{615}
\newcommand{\StructuredLibsAllInstructions}{11{,}211}

\newcommand{\StructuredLibsAllCoveredWithCall}{426}

\newcommand{\StructuredLibsAllCoveredPercent}{100.0}

\newcommand{\StructuredLibsAllInformativePercent}{3.1}

\newcommand{\StructuredLibsAllSingletonPlot}{0.7716}

\newcommand{\StructuredLibsAllNarrowedPlot}{2.2799}

\newcommand{\StructuredLibsAllFullWordRangePlot}{95.4865}

\newcommand{\StructuredLibsAllFloatPlot}{1.4620}

\newcommand{\StructuredSpectestModules}{833}
\newcommand{\StructuredSpectestAllFunctions}{3{,}104}
\newcommand{\StructuredSpectestAllCovered}{3{,}018}
\newcommand{\StructuredSpectestAllInstructions}{14{,}276}

\newcommand{\StructuredSpectestAllCoveredWithCall}{463}

\newcommand{\StructuredSpectestAllCoveredPercent}{97.2}

\newcommand{\ContainmentSpectestSteps}{9{,}022{,}174}

\newcommand{\ContainmentSpectestInvocations}{16{,}284}

\newcommand{\ContainmentSpectestCoveredChecks}{8{,}650{,}022}

\newcommand{\ContainmentSpectestCoveredFailed}{0}

\newcommand{\ContainmentSpectestUncoveredChecks}{827}

\newcommand{\ContainmentSpectestUncoveredFailed}{16}

\newcommand{\ContainmentSpectestUncoveredFailureSites}{6}
\newcommand{\ContainmentPolybenchSteps}{153{,}659{,}068}

\newcommand{\ContainmentPolybenchInvocations}{120}

\newcommand{\ContainmentPolybenchCoveredChecks}{151{,}556{,}755}

\newcommand{\ContainmentPolybenchCoveredFailed}{0}

\newcommand{\ContainmentPolybenchUncoveredChecks}{0}

\newcommand{\ContainmentPolybenchUncoveredFailed}{0}

\newcommand{\ContainmentLibsSteps}{33{,}292{,}024}
\newcommand{\ContainmentLibsHostCallStops}{6}
\newcommand{\ContainmentLibsInvocations}{8}

\newcommand{\ContainmentLibsCoveredChecks}{32{,}383{,}168}

\newcommand{\ContainmentLibsCoveredFailed}{0}

\newcommand{\ContainmentLibsUncoveredChecks}{0}

\newcommand{\ContainmentLibsUncoveredFailed}{0}

\newcommand{\ProofBuilderLines}{982}
\newcommand{\ProofRelationLines}{268}
\newcommand{\ProofTransferLines}{2,583}
\newcommand{\ProofHeightLines}{196}
\newcommand{\ProofControlLines}{498}
\newcommand{\ProofSimulationLines}{1,422}
\newcommand{\ProofCallsLines}{890}
\newcommand{\ProofMainLines}{571}
\newcommand{\ProofTotalLines}{7,410}
\newcommand{\TrustSourceFiles}{65}
\newcommand{\TrustAllowedOccurrences}{1}
\newcommand{\TrustDeclarations}{98}
\newcommand{\ContainmentTotalCoveredChecks}{192,589,945}
\newcommand{\ContainmentLibsBudgetExhausted}{2}
\newcommand{\ConformanceCoreFiles}{74}
\newcommand{\ConformanceCoreAssertions}{18,657}
\newcommand{\ConformanceLaterFiles}{5}
\newcommand{\ConformanceLaterAssertions}{5,978}
\newcommand{\PolybenchKernels}{30}
\newcommand{\FragmentInstructionCases}{175}

\colorlet{codeinstr}{blue!55!black}
\colorlet{codedecl}{green!40!black}
\lstdefinelanguage{WasmText}{
  sensitive=true,
  alsoletter={.},
  morekeywords=[1]{i32.const,block,br,end,local.set,local.get,
    global.set,global.get,call},
  morekeywords=[2]{func,result,local,global,mut},
  morekeywords=[3]{i32},
  comment=[l]{;;},
  literate={\$}{{\textdollar}}1,
}
\lstdefinestyle{wat}{
  language=WasmText,
  basicstyle=\figfont\ttfamily,
  columns=fixed, basewidth=0.5em,
  keywordstyle=[1]\color{codeinstr}\bfseries,
  keywordstyle=[2]\color{codedecl}\bfseries,
  keywordstyle=[3]\color{codedecl},
  commentstyle=\color{black!55}\itshape,
  backgroundcolor=\color{black!4},
  frame=l, framerule=1pt, rulecolor=\color{codeinstr},
  framesep=4pt, xleftmargin=16pt, framexleftmargin=0pt,
  numbers=left, numbersep=8pt, firstnumber=1,
  numberstyle=\figfont\sffamily\color{black!50},
  aboveskip=\medskipamount, belowskip=\medskipamount,
  escapeinside={(*@}{@*)},
}
\newcommand{\codecallout}[1]{\smash{\tikz[baseline=(c.base)]\node[circle,
  fill=codeinstr, text=white, inner sep=0pt, minimum size=10pt,
  font=\figfont\sffamily\bfseries] (c) {#1};}}

\title{\texorpdfstring{Proteus: A WebAssembly Analyzer Proved Sound\\Against Its Own Control-Flow Graph}{Proteus: A WebAssembly Analyzer Proved Sound Against Its Own Control-Flow Graph}}
\titlerunning{Proteus: A Wasm Analyzer Proved Sound Against Its CFG}

\begin{document}
\maketitle

\begin{abstract}
\setlength{\parindent}{1em}%
A WebAssembly branch can discard operands as it unwinds the runtime stack.
A control-flow graph (CFG) that records only the branch target can therefore
propagate an interval for the wrong operand, even when the solver returns a
valid post-fixpoint for that graph.

We present \tool{}, an executable WebAssembly interval analyzer in Lean~4.
We relate the CFG produced by its builder to the steps of SolidWasm's
executable interpreter. For a function that passes three checks on stack
heights, convergence, and call arities, the theorem describes successful
executions under explicit instance, store, and entry-frame assumptions.
Whenever the function's frame has remained active and is executing an
instruction represented in the CFG, some node with the corresponding CFG
instruction has a converged interval state containing the concrete values.
The proof follows the builder through nested control and uses step locality
to account for calls. It exposed two soundness bugs involving discarded
operands at branches and stale globals after calls.

Every function in our \StructuredPolybenchModules{} PolyBench and
\StructuredLibsModules{} library modules passes the three checks, as do
\StructuredSpectestAllCoveredPercent\% of functions in our spec-test corpus.
Across the three corpora, a dynamic checker found no violation in
\ContainmentTotalCoveredChecks{} comparisons in functions that passed.
Only \StructuredPolybenchAllInformativePercent\% of typed local facts in
PolyBench exclude any value of their type.

\end{abstract}

\section{Introduction}
\label{sec:introduction}

WebAssembly (Wasm) is a portable, typed bytecode used in browsers, serverless
platforms, plugins, and other isolation boundaries
\cite{wasm-semantics-1,rossberg2021webassembly}. A static analyzer for Wasm
decodes and validates a module, builds a control-flow graph (CFG) per
function, and computes an abstract fixpoint over it. Proof assistants can
verify each piece in isolation: abstract-domain laws, transfer functions, the
fixpoint algorithm. These local results do not make the analyzer sound,
because the graph the solver consumes has not been related to execution.

Wasm makes this gap concrete. Execution has no program counter: the position
is the remaining instruction list together with labels on the runtime stack.
A CFG builder desugars \texttt{block}, \texttt{loop}, and \texttt{if} into
synthetic nodes and turns branches into edges. A branch to a label keeps only
the label's arity of operands and discards the rest; a target-only CFG edge
carries the whole abstract stack. If such a branch resumes inside the
function, the abstract stack can retain an operand that execution discarded.
Neither the instruction transfer nor the fixpoint certificate checks this edge
against the runtime stack.

\paragraph{This paper.}
\tool{} is an executable interval analyzer for Wasm written in Lean~4 on top
of SolidWasm, a Lean~4 Wasm infrastructure (decoder, validator, small-step
interpreter, CFG builder, generic worklist solver). We prove the analyzer
sound against its own CFG builder and SolidWasm's interpreter:

\begin{quote}
For a function whose analysis passes the height, convergence, and
call-signature checks, under the instance, store, and entry-frame assumptions
of Theorem~\ref{thm:main}, every configuration reached by successful steps
while its frame stays active and it executes an instruction with a CFG node
lies in the converged abstract state of some node carrying the corresponding
CFG instruction.
\end{quote}

The theorem covers arbitrarily nested structured control, \texttt{br},
\texttt{br\_if}, and \texttt{br\_table} including loop back edges, direct and
indirect calls into arbitrary callee code, globals, and every straight-line
instruction the builder emits. Its executable premises (the height check,
solver convergence, and call signatures in the converged states) are reported
by the analyzer for each function. The remaining premises concern the module
instance, store, and calling convention (Table~\ref{tab:claims}); in particular,
distinct global addresses must be assumed and can fail for aliased imports.

\paragraph{Contributions.}
\begin{enumerate}
\item A machine-checked soundness theorem for an executable Wasm abstract
  interpreter over its actual CFG builder and an executable interpreter,
  covering structured control, branches, calls, and globals
  (\S\ref{sec:formal}).
\item A proof technique for this setting: the CFG builder, defunctionalized
  into builder frames, is simulated alongside execution, with coverage
  carried from the builder's live predecessors along the edges it adds
  (\S\ref{sec:invariant}); calls become a single abstract step through a
  step-locality theorem (\S\ref{sec:calls}).
\item Two soundness bugs in the analyzer that the proof exposed, each with a
  valid Wasm counterexample; one is fixed, the other is excluded by an
  executable check that the theorem consumes (\S\ref{sec:bugs}).
\item An evaluation on PolyBench, small libraries, and the WebAssembly spec
  test suite: the theorem's executable premises hold for every PolyBench and
  library function and for \StructuredSpectestAllCoveredPercent\% of spec-test
  functions, and a dynamic containment checker performs \ContainmentTotalCoveredChecks{}
  comparisons at covered program points without a violation
  (\S\ref{sec:evaluation}).
\end{enumerate}

\section{Analyzer and Trusted Base}
\label{sec:tool}

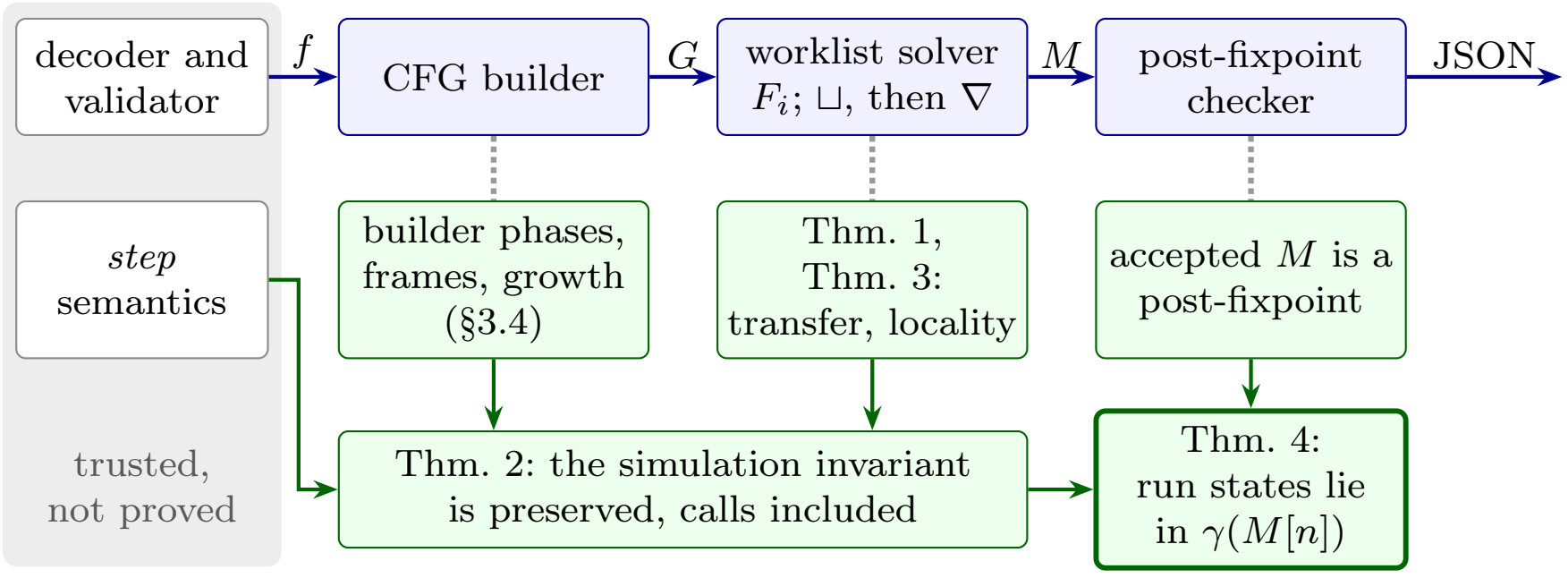
\begin{figure}[t]
\centering
\begin{tikzpicture}[
  font=\figfont,
  box/.style={rectangle, rounded corners=2pt, align=flush center,
    inner sep=2pt, text width=2.15cm},
  exec/.style={box, draw=blue!55!black, fill=blue!6, minimum height=0.86cm},
  trusted/.style={box, draw=black!45, fill=white, text width=1.72cm},
  proved/.style={box, draw=green!40!black, fill=green!7,
    minimum height=1.16cm},
  headline/.style={proved, line width=1.1pt},
  data/.style={-{Stealth[length=1.8mm]}, thick, draw=blue!55!black},
  uses/.style={-{Stealth[length=1.8mm]}, thick, draw=green!40!black},
  about/.style={densely dotted, very thick, draw=black!40},
  dlabel/.style={above, inner sep=1.5pt}
]
\fill[black!7, rounded corners=3pt] (-0.08,0.55) rectangle (1.98,-3.62);

\node[trusted, minimum height=0.86cm] (dec) at (0.95,0)
  {decoder and\\validator};
\node[exec] (cfg) at (3.55,0) {CFG builder};
\node[exec] (sol) at (6.35,0) {worklist solver\\$F_i$; $\sqcup$, then $\nabla$};
\node[exec] (chk) at (9.15,0) {post-fixpoint\\checker};

\draw[data] (dec) -- node[dlabel] {$f$} (cfg);
\draw[data] (cfg) -- node[dlabel] {$G$} (sol);
\draw[data] (sol) -- node[dlabel] {$M$} (chk);
\draw[data] (chk) -- node[dlabel] {JSON} (11.45,0);

\node[trusted, minimum height=1.16cm] (step) at (0.95,-1.5)
  {\textit{step}\\semantics};
\node[proved] (spec) at (3.55,-1.5)
  {builder phases,\\frames, growth\\(\S\ref{sec:builder})};
\node[proved] (t1) at (6.35,-1.5)
  {Thm.~\ref{thm:fragment}, Thm.~\ref{thm:locality}:\\transfer, locality};
\node[proved] (t2) at (9.15,-1.5)
  {accepted $M$ is a\\post-fixpoint};

\draw[about] (cfg) -- (spec);
\draw[about] (sol) -- (t1);
\draw[about] (chk) -- (t2);

\node[align=center, text width=1.72cm, text=black!65] at (0.95,-3.05)
  {trusted,\\not proved};
\node[proved, text width=4.95cm, minimum height=0.86cm] (inv) at (4.95,-3.05)
  {Thm.~\ref{thm:step}: the simulation invariant\\is preserved, calls included};
\node[headline] (main) at (9.15,-3.05)
  {Thm.~\ref{thm:main}:\\run states lie\\in $\gamma(M[n])$};

\draw[uses] (spec.south) -- (spec.south |- inv.north);
\draw[uses] (t1.south) -- (t1.south |- inv.north);
\draw[uses] (t2) -- (main);
\draw[uses] (inv) -- (main);
\draw[uses] (step.east) -- ++(0.22,0) |- (inv.west);
\end{tikzpicture}
\caption{\tool{} architecture. Top: the executable pipeline. Middle: the Lean
result about each stage (dotted). Bottom: how they compose into the main
theorem. The shaded column is trusted and conformance-tested, not proved.}
\Description{A Wasm binary passes through the decoder and validator, the CFG
builder, the worklist solver, and the post-fixpoint check. Below them are the
builder specification, fragment transfer soundness with step locality, and
certificate soundness, which the simulation invariant composes into the main
theorem.}
\label{fig:architecture}
\end{figure}

Fig.~\ref{fig:architecture} shows the executable pipeline, the Lean result
about each stage, and how they compose into the main theorem.

\paragraph{SolidWasm.}
SolidWasm is packaged independently of \tool{} and provides the Wasm
syntax, binary decoding, validation, an executable small-step
interpreter, two CFG representations, and domain-independent lattice,
transfer, and solver interfaces. Its Core~1.0 adapter runs the pinned spec
test suite and reports failed and unsupported commands rather than dropping
them; the pinned run passes all \ConformanceCoreAssertions{} assertion commands. A separate check
runs the \ConformanceLaterFiles{} relevant files from the specification's Wasm~2.0 release under
the later-toolchain profile and passes all \ConformanceLaterAssertions{} assertions for saturating
conversions, sign extension, \texttt{memory.copy}, and \texttt{memory.fill}.
These are conformance results, not semantic proofs. The theorems of
\S\ref{sec:formal} are stated against SolidWasm's $\mathit{step}$ function
and the decoded function body; they trust the decoder, the validator, and the
fidelity of $\mathit{step}$ to the specification.

\paragraph{Domains and transfer.}
The abstract state holds interval environments for locals and globals, an
abstract operand stack, a reachability flag, and optional memory and
control-flow components. The theorem concerns the intervals; the optional
components are experimental diagnostics. Integer add, subtract, and multiply
return the interval hull when no represented operand pair wraps
around and the bounded word range otherwise. A call pops its arguments,
pushes unknown results, and forgets the globals; it reads the callee's
arities from an analysis context carried in the state.

\paragraph{CFG, solver, and certificate.}
The solver consumes the legacy CFG: one node per straight-line instruction,
synthetic \texttt{nop} nodes for block and loop merges and loop headers, a
\texttt{br\_if 0} node for each \texttt{if} condition, and target-only edges.
SolidWasm also contains a richer semantic CFG with edge-specific stack
actions, used by a separate experimental solver. The legacy solver joins for the
first ten strict updates of a node and widens afterwards, within an iteration
budget. Before it exposes a converged result it checks that the result is a
post-fixpoint: the entry state includes the initial state and every edge is
stable under transfer. Soundness uses only this checked certificate, never the
worklist's history.

\paragraph{Command line.}
The command line decodes and validates a module, builds each function's CFG,
runs the solver, and emits JSON. For every function it reports the theorem's
executable premises: convergence, the stack-height check
(\S\ref{sec:heights}), and the call arities carried by reachable call
states (\S\ref{sec:calls}), together with their conjunction \texttt{covered}.
It also names the instance, store, and entry-frame hypotheses it cannot
check; Table~\ref{tab:claims} lists these with the restrictions on the
observed run.

\section{From Concrete Execution to Analyzer Soundness}
\label{sec:formal}

Each definition and theorem below names its Lean counterpart. We suppress
implementation parameters and write successful lookups as array subscripts.

\subsection{Abstract Domain and Configuration Relation}
\label{sec:domain}

\begin{definition}[Intervals]
\label{def:interval}
A bound is $b\in\mathbb{Z}\cup\{-\infty,+\infty\}$. The interval domain is
$\mathbb{I}=\{\bot\}\cup\{[l,h]\mid l,h\text{ are bounds}\}$ with the endpoint order, join, and
the widening that sends an unstable endpoint to infinity. Writing $\lfloor
v\rfloor$ for the unsigned value of an integer word, $v\in\gamma_I([l,h])$ iff
$l\le\lfloor v\rfloor\le h$; every float lies in every non-$\bot$ interval, and
$\gamma_I(\bot)=\emptyset$. \leanname{valueIntervalGC}
\end{definition}

An abstract state $\hat\sigma$ has interval environments for locals and
globals, an abstract operand stack (head on top), a reachability flag, and
optional memory and control-flow components that the relation below ignores.

A SolidWasm configuration is $c=(\mathit{store},\mathit{stack},\mathit{instrs})$.
The runtime stack interleaves values with $\mathsf{label}$ and
$\mathsf{loopLabel}$ entries for structured control and $\mathsf{frame}$
entries for activations; the position is the remaining instruction list, not a
program counter. The abstract stack has no labels. The relation therefore
reads the concrete operands \emph{through} labels:

\begin{definition}[Operands and configuration relation]
\label{def:cing}
$\mathit{ops}(c)$ is the list of $\mathsf{value}$ entries of $c.\mathit{stack}$
above the nearest $\mathsf{frame}$, top first, skipping labels.
$c\in\gamma(\hat\sigma)$ iff $\hat\sigma$ is reachable; the nearest frame's
locals $L$ satisfy $L_j\in\gamma_I(\hat\sigma.\mathit{locals}[j])$;
$\mathit{ops}(c)_j\in\gamma_I(\hat\sigma.\mathit{stack}_j)$ for every $j$, where
positions beyond the abstract stack read as $\bot$; and for the frame's module
instance $\mathit{inst}$, every global index $x$ with
$\mathit{inst}.\mathit{globalAddrs}[x]=a$ and $\mathit{store}.\mathit{globals}[a]=g$
satisfies $g.\mathit{value}\in\gamma_I(\hat\sigma.\mathit{globals}[x])$.
\leanname{frameValues, CInG}
\end{definition}

$\gamma$ is monotone in the order that the solver's certificate checks
(\lean{CInG.mono}). It depends only on the frame's locals, $\mathit{ops}$, the
frame's instance, and the store's globals, so administrative steps that change
none of them preserve it.

\subsection{The Straight-Line Fragment}
\label{sec:fragment}

The builder emits every instruction other than \texttt{block}, \texttt{loop},
\texttt{if}, \texttt{br}, \texttt{br\_if}, \texttt{br\_table}, \texttt{return},
and \texttt{unreachable} as one CFG node. The table $\mathit{arity}(i)=(k,m)$
lists \FragmentInstructionCases{} of them with their operand arity: all numeric operations, conversions,
comparisons, \texttt{drop} and \texttt{select}, local and global accesses,
loads, stores, and \texttt{memory.size/grow/copy/fill}. Calls are added in
\S\ref{sec:calls}.

\begin{theorem}[Fragment transfer soundness]
\label{thm:fragment}
If $\mathit{arity}(i)=(k,m)$ and $\mathit{step}(c)=\mathsf{ok}\,c'$ with
$c.\mathit{instrs}=i::\mathit{rest}$, then (i) $c.\mathit{stack}$ starts with
$k$ values, $c'.\mathit{stack}$ starts with $m$ values, the stacks below agree
up to the nearest frame's locals, and $c'.\mathit{instrs}=\mathit{rest}$; and
(ii) if the frame's instance has pairwise distinct global addresses, then
$c\in\gamma(\hat\sigma)$ implies $c'\in\gamma(F_i(\hat\sigma))$ for the
production transfer $F_i$. \leanname{simpleArity_sound}
\end{theorem}

\begin{proof}[sketch]
One lemma per instruction class: a shape lemma for SolidWasm's step and a
value lemma for the transfer. Most transfers return $\top$, the bounded word
range, or $[0,1]$ and need only the result's type. Comparisons, constants,
\texttt{select}, locals, and globals need exact facts; \texttt{global.set}
needs distinct addresses so that no other global index aliases the written
one. Add, subtract, and multiply return the interval hull when no
represented operand pair wraps and the word range otherwise
(\lean{wordAdd_sound_i32} and its siblings). \qed
\end{proof}

\subsection{Tidy Branches and the Height Check}
\label{sec:heights}

A concrete branch to label $\ell$ keeps the label's arity of values and
discards every other value above the label. The legacy CFG has no unwinding
edges: the target receives the whole abstract stack. When a branch discards
values the two stacks fall out of alignment, which is unsound
(\S\ref{sec:bugs}). We call a branch \emph{tidy} if it discards nothing.

The check $\mathit{heights}$ computes the operand height at every program
point it visits. Its context $\Delta$ lists, for each enclosing label, the arity $a$ a
branch to it carries and the height $s$ of the operand segment below it. With
current height $h$, a branch to label $\ell<|\Delta|$ is tidy iff
\[
h+\textstyle\sum_{i<\ell} s_i \;=\; a_\ell .
\]
Along the instruction sequences it visits, the check requires a known arity
and enough operands for each straight-line instruction or call. A structured
body that falls through must end at its result arity. Each target of
\texttt{br}, \texttt{br\_if}, or \texttt{br\_table} that names an enclosing
structured label must be tidy. A branch that exits the function needs no
tidiness check because the theorem observes its frame only while active.
Tidiness is an extra restriction on validated code. A \texttt{block} with $p$ parameters and $r$ results entered
at height $h$ extends the context with $(r,h-p)$ and checks the body from $p$;
a \texttt{loop} uses its parameter count as branch arity; an \texttt{if} pops
the condition first. Code after an unconditional branch is unreachable and
not checked. \leanname{checkFunctionHeights}

\subsection{The Builder as Phases and Frames}
\label{sec:builder}

The legacy builder is a structural recursion that threads a state $s$: the
next node id, the node map, the set $P$ of live predecessors, and a stack of
branch targets. We split each structured case into phases, for example
\[
\mathit{build}(\texttt{block}\,B,\,s) \;=\;
\mathit{exitBlock}_{m}\big(\mathit{build}(B,\,\mathit{enterBlock}(s))\big),
\qquad m = s.\mathit{nextId},
\]
where $\mathit{enterBlock}$ allocates the merge node $m$ and pushes its label,
and $\mathit{exitBlock}_m$ pops the label, connects $P$ to $m$, and continues
from $\{m\}$. \texttt{loop} additionally allocates a header that the live
predecessors and every back edge reach; \texttt{if} allocates a condition node
whose instruction is \texttt{br\_if 0}, builds both arms from it, and
connects their exits to the merge node.

The work that remains after a nested body is built is defunctionalized into
\emph{builder frames} $\mathsf{block}_m(\mathit{rest})$,
$\mathsf{loop}_m(\mathit{rest})$, $\mathsf{ifThen}_{k,m}(B_2,\mathit{rest})$,
and $\mathsf{ifElse}_m(\mathit{rest})$, and $\mathit{runK}(K,t)$ completes a
frame stack $K$ from state $t$. For example
\[
\begin{aligned}
&\mathit{runK}\big(K,\mathit{build}(\texttt{block}\,B::\mathit{rest},\,s)\big)\\
&\quad=\mathit{runK}\big(\mathsf{block}_m(\mathit{rest})::K,\;
\mathit{build}(B,\mathit{enterBlock}(s))\big).
\end{aligned}
\]
(\lean{runK_block}). Every builder operation only adds: existing nodes keep their instruction and
gain successors (\lean{buildBody_preserves}, \lean{runK_preserves}). Hence any
node or edge present in an intermediate state is present in the final CFG.

\subsection{The Simulation Invariant}
\label{sec:invariant}

Fix a function $f$, its CFG $G=\mathrm{cfg}(f)$, the converged state map $M$,
and the frame below which the activation runs. A configuration $c$ is
\emph{covered} by a set of nodes $P$ if some $p\in P$ has
$c\in\gamma(F_{\mathit{instr}(p)}(M[p]))$.

\begin{definition}[Simulation invariant]
\label{def:at}
$\mathit{At}(c,s,\vec\phi)$ holds for a builder state $s$ and a list of frames
$\vec\phi$, one per enclosing structured instruction, if:
(1) $c.\mathit{stack}$ consists of the innermost operand segment, then for each
frame its concrete label and the segment below it, then the activation's
frame;
(2) $\mathit{runK}(\vec\phi,\mathit{build}(c.\mathit{instrs},s))$ is the
builder's final state;
(3) $s$ satisfies the builder's allocation invariant, its branch-target stack
is the frames' targets, and the frames' merge, header, and condition nodes
exist;
(4) the height check accepts $c.\mathit{instrs}$ in the frames' context at the
current segment's height, and accepts each frame's continuation; each
\texttt{loop} frame also stores the builder state at the start of its body and
the corresponding builder equation, for re-entry by a back edge; and
(5) $c$ is covered by $s.P$.
\leanname{SimCtx.At}
\end{definition}

Clause (5) is the analysis half. Whenever the next instruction gets a node
$n$, the builder adds an edge from every live predecessor to $n$; the edge
survives into $G$ by (2) and growth, and the post-fixpoint carries the
description to $n$:

\begin{lemma}[Coverage flows along edges]
\label{lem:cover}
If $c$ is covered by $P$, node $n$ exists, and every $p\in P$ has an edge to
$n$ in $G$, then $c\in\gamma(M[n])$. \leanname{SimCtx.Covered.to_node}
\end{lemma}

\begin{theorem}[Simulation step]
\label{thm:step}
Assume the context's node coverage, edge stability, instance and transfer
conditions (\lean{SimCtx.Valid}), call-state signatures
(\lean{SimCtx.CallsOK}), and store-function typing
(\lean{SimCtx.FuncsOK} for the store of $c$).
If $\mathit{At}(c,s,\vec\phi)$ and $\mathit{step}(c)=\mathsf{ok}\,c'$, then
$\mathit{At}(c',s',\vec\phi')$ for some $s',\vec\phi'$, or $c'$ has popped the
activation's frame, or $c'$ is inside a call (\S\ref{sec:calls}).
\leanname{SimCtx.inv_step}
\end{theorem}

\begin{proof}[sketch]
By the next instruction, one lemma each.
\emph{Straight-line} (\lean{sim_simple}): the builder emits node $n$ and
connects $s.P$ to it; Lemma~\ref{lem:cover} places $c$ in $M[n]$,
Theorem~\ref{thm:fragment} places $c'$ in $F_i(M[n])$, so $c'$ is covered by
$\{n\}$, and the segment heights follow from the operand shape.
\emph{\texttt{block}} (\lean{sim_block}): SolidWasm pushes a label below the
parameters, which leaves $\mathit{ops}$ unchanged; we push the frame
$\mathsf{block}_m$ and continue from $\mathit{enterBlock}(s)$, whose live set
is unchanged.
\emph{\texttt{loop}} (\lean{sim_loop}): as \texttt{block}, but coverage moves
to the header through the edges $\mathit{enterLoop}$ adds, and the frame
records the body's start state.
\emph{\texttt{if}} (\lean{sim_if}): the condition node pops the condition like
the concrete step; then-arm and else-arm continue from
$\mathit{enterIf}(s)$ and from the state after building the then-arm,
respectively.
\emph{End of a body} (\lean{sim_end}): the check gives height $=$ result arity,
so popping the label keeps $\mathit{ops}$; the exit phase connects the live
set to the merge node.
\emph{Branches} (\lean{sim_branch}): tidiness makes the unwinding keep
$\mathit{ops}$. The target frame splits the frame stack, and the runK equation
yields the builder state after the target construct, whose live set is its
merge node; for a loop target, the state stored at loop entry. The edge from
the branch's source to the target gives coverage there. \qed
\end{proof}

\subsection{Calls}
\label{sec:calls}

A call is one CFG node, but its callee runs many steps on top of the caller.
Two facts make it a single abstract step. First, a successful interpreter
step preserves the stack below the current activation.

\begin{theorem}[Step locality]
\label{thm:locality}
If $c.\mathit{stack}=U\cdot\mathsf{frame}\cdot W$ where $U$ contains no frame
and $\mathit{step}(c)=\mathsf{ok}\,c'$, then $c'.\mathit{stack}=U'\cdot
\mathsf{frame}'\cdot W$ with the same arity and instance, or
$c'.\mathit{stack}=\vec v\cdot W$ with $|\vec v|$ equal to the frame's arity
and $c'.\mathit{instrs}=[\,]$. \leanname{step_act}
\end{theorem}

Second, a callee started above the caller's continuation label either keeps
running above it or returns exactly its declared results
(\lean{callee_step}). This relies on SolidWasm trapping when a function
returns fewer values than its arity; previously it truncated the result list,
a state that validated code never reaches and that the specification does
not reduce. Steps also never change the store's functions (\lean{step_funcs}),
so the callee's type stays the one the module declares.

The call transfer pops the arguments, pushes $\top$ for each result, and sets
the globals to $\top$. Its arities come from the analysis context carried in
the abstract state. At reachable call nodes, an executable check compares
the argument and result counts with the module's arities
(\lean{checkCallSignatures_sound}). At the call, the simulation records a
\emph{pending return}: for every store and every result list of the right
length, the configuration resuming at the call's continuation satisfies
$\mathit{At}$ (\lean{SimCtx.sim_call}). Results and globals are $\top$, and
locality keeps the caller's frame and the operands below the arguments.

\subsection{Main Theorem}
\label{sec:main}

\begin{theorem}[Structured-control analyzer soundness]
\label{thm:main}
Let $f$ pass the height check under the module's types, let the solver
converge on $\mathrm{cfg}(f)$ from $\hat\sigma_0$ with result $M$, and let
$M$'s reachable call nodes carry the module's argument and result counts.
Let a run start at the body of $f$ in a frame of
$f$ whose instance has the module's types and distinct global addresses, in a
store where each Wasm function addressed by that instance has the type
declared at its module index, from $c_0\in\gamma(\hat\sigma_0)$.
If every step up to $c_j$ succeeds, $f$'s frame stays on the stack, $f$'s
frame is the topmost one in $c_j$, and its next instruction $i$ has
$\mathit{nodeInstr}(i)=\mathsf{some}(i')$, then some CFG node $n$ carries $i'$ and
$c_j\in\gamma(M[n])$.
\leanname{structured_analyzer_sound}
\end{theorem}

\lean{nodeInstr} maps \texttt{if} to \texttt{br\_if 0} and has no value for
\texttt{block}, \texttt{loop}, or unconditional \texttt{br}. It preserves
all other instructions. When several nodes carry $i'$, the statement asserts
existence. The proof constructs its witness from the builder state at that
occurrence.

\begin{proof}[sketch]
The run invariant (\lean{run_state}) holds at every step: at entry by the
builder's initial state and the certificate's entry inclusion
(\lean{funcCtx_init}); afterwards by Theorem~\ref{thm:step}, by
\lean{callee_step} inside calls, and by the pending return when a callee
returns. A running callee contradicts $f$'s frame being topmost
(\lean{not_callee_atLevel}). A just-returned callee has an empty instruction
list. Thus $c_j$ satisfies $\mathit{At}$, and
Lemma~\ref{lem:cover} applies to the node the builder allocates next. \qed
\end{proof}

\lean{cli_structured_sound} instantiates Theorem~\ref{thm:main} with the
command line's entry state. This state covers the frame's locals when their
count is at most the number of parameters plus declared locals, and covers
the instance's globals when their count fits the module's global count
(\lean{cli_entry_covers}). The
analyzer reports the three executable premises per function.
Table~\ref{tab:claims} lists every hypothesis of the theorem and how it is
discharged, and Table~\ref{tab:size} gives the size of the development.

\begin{table}[t]
\centering
\caption{Hypotheses of \texttt{cli\_structured\_sound} and how each is
discharged. The last group is trusted infrastructure, not a hypothesis.}
\label{tab:claims}
\tablesetup
\begin{tabular}{@{}p{6.6cm}@{\quad}>{\raggedright\arraybackslash}p{4.9cm}@{}}
\toprule
\textbf{Hypothesis} & \textbf{Discharged by}\\
\midrule
\rowgroup{2}{Analysis of $f$}
$f$ and its type are entries of the module & choice of the analyzed function\\
Height check accepts the body & executable, reported per function\\
Solver converges & executable, reported per function\\
Reachable call states carry the module's arities & executable, reported per function\\
\midrule
\rowgroup{2}{Instance and store}
Instance types; at most the module's globals & instantiation\\
Distinct global addresses & assumed; can fail for aliased imports\\
Wasm functions addressed by the instance have the declared types & instantiation and linking\\
Entry locals fit parameters plus declared locals & calling convention\\
\midrule
\rowgroup{2}{Observed run}
Run starts at $f$'s body in that frame & restriction on the run\\
Every step up to $c_j$ succeeds & restriction on the run\\
$f$'s frame stays on the stack & restriction on the run\\
$f$'s frame is topmost in $c_j$ & restriction on the observation\\
$c_j$'s next instruction has a CFG node & restriction on the observation\\
\midrule
\rowgroup{2}{Trusted, not a hypothesis}
Decoder, validator, \textit{step} fidelity & conformance-tested\\
\bottomrule
\end{tabular}
\end{table}

\begin{table}[t]
\centering
\caption{Size of the Lean development behind Theorem~\ref{thm:main}.
Physical lines, including comments and blank lines; generated from source.}
\label{tab:size}
\tablesetup
\begin{tabular}{@{}l@{\quad}r@{}}
\toprule
\textbf{Component} & \textbf{Lines}\\
\midrule
Builder phases, frames, growth (SolidWasm) & \ProofBuilderLines\\
Configuration relation and fragment table & \ProofRelationLines\\
Fragment transfer soundness, word arithmetic & \ProofTransferLines\\
Height check & \ProofHeightLines\\
Control-step successors & \ProofControlLines\\
Simulation invariant and cases & \ProofSimulationLines\\
Step locality and calls & \ProofCallsLines\\
Premise checks, main theorem, CLI instance & \ProofMainLines\\
\midrule
Total & \ProofTotalLines\\
\bottomrule
\end{tabular}
\end{table}

\paragraph{Trust audit.}
A source scan of \TrustSourceFiles{} production Lean files finds no
\texttt{sorry}, \texttt{admit}, project \texttt{axiom}, or \texttt{partial}.
It records \TrustAllowedOccurrences{} explicitly allowlisted \texttt{unsafe}
implementation: the semantic candidate's runtime path matcher uses pointer
equality as a shortcut for structural equality. This executable optimization
is trusted; the logical definition uses structural equality, and the legacy
theorem and pinned containment experiment do not depend on the candidate's
matcher. An axiom audit of \TrustDeclarations{} named declarations, including
the main theorem and its CLI specialization, observes only \texttt{propext},
\texttt{Quot.sound}, and \texttt{Classical.choice}. The counts are generated
from a source-hash-checked report. These are dependency facts; the theorem
statements above define what is claimed.

\section{Two Bugs the Proof Found}
\label{sec:bugs}

Proofs restricted to single-construct function shapes, or to a relation
without globals, avoid both defects below. Attempting the general argument
located them, and each yields a small valid module on which the analyzer was
unsound.

\paragraph{Branches that discard operands.}
Consider
\begin{lstlisting}[style=wat]
(func (result i32) (local i32)
  i32.const 5          ;; stack: 5
  block
    i32.const 1        ;; stack: 1 above 5
    br 0               (*@\codecallout{1}@*)
  end                  ;; stack: 5
  local.set 0          (*@\codecallout{2}@*)
  local.get 0)
\end{lstlisting}
The branch \texttt{br 0}~\codecallout{1} keeps the block's zero results and
discards the \texttt{1} above the block's label, so
\texttt{local.set}~\codecallout{2} stores~5 and the
function returns~5. The legacy CFG connects the node of
\texttt{i32.const 1} directly to the block's merge node, so the merge node
receives the abstract stack $[[1,1],[5,5]]$ and \texttt{local.set} binds
local~0 to $[1,1]$. The converged state before \texttt{local.get 0} therefore
claims local~0 $\in[1,1]$ while its concrete value is~5. The solver's
post-fixpoint certificate passes, as do the transfer lemmas; the error lies in
the correspondence between execution and the CFG.

SolidWasm's semantic CFG gives these edges their own stack actions. For the
legacy CFG, the height check of \S\ref{sec:heights} rejects a checked branch
to an enclosing structured label when it would discard operands. The analyzer
reports the function as outside the theorem's scope. Every function in our
compiled C corpora passes the check (\S\ref{sec:evaluation}).

\paragraph{Globals across calls.}
In
\begin{lstlisting}[style=wat]
(global $g (mut i32) (i32.const 0))
(func $set5 (global.set $g (i32.const 5)))
(func (result i32) (local i32)
  i32.const 0
  global.set $g        ;; g = 0
  call $set5           (*@\codecallout{1}@*)
  global.get $g        (*@\codecallout{2}@*)
  local.set 0
  local.get 0)
\end{lstlisting}
the call transfer~\codecallout{1} kept the caller's abstract globals, so the
analyzer claimed $g\in[0,0]$ at \texttt{global.get}~\codecallout{2} and
local~0 $\in[0,0]$ at the end, while both are 5. The relation of the earlier proofs did not mention globals at all, so no
proof obligation could fail. The call transfers now set the globals to
$\top$, which the call case of the main theorem requires.

Both counterexamples are regression tests. The containment checker of
\S\ref{sec:evaluation} reports the first one exactly at \texttt{local.set 0}
and \texttt{local.get 0}.

\section{Evaluation}
\label{sec:evaluation}

We measure how often functions satisfy the theorem's executable premises,
whether observed values fall inside the predicted intervals, and how often
those intervals exclude values of the local's type.

\paragraph{Corpora.}
All binaries are committed with SHA-256 manifests and pinned sources
(Table~\ref{tab:corpora}).
\emph{PolyBench/C 4.2.1-beta}: the \PolybenchKernels{} kernels with the MINI dataset, built with
wasi-sdk~29 at \texttt{-O0} to \texttt{-O3}. These are clang's
linked outputs, with its default wasm32 target features: no \texttt{-mcpu}
restriction and no post-link rewriting. They contain sign extension,
\texttt{memory.copy/fill}, padded \texttt{call\_indirect} table indices, and
saturating float-to-int conversions, all accepted by SolidWasm's
later-toolchain profile. We separate application functions (each
kernel, its initializer and printer, and \texttt{main}) from libc using the
name section. \emph{Libraries}: zlib, cJSON, picohttpparser, and a SHA-256
implementation with test harnesses at \texttt{-O0} and \texttt{-O2},
built by the same pipeline. \emph{Spec suite}: the plain \texttt{module}
commands in the \ConformanceCoreFiles{} top-level files of the pinned Core~1.0
suite. This excludes modules nested in assertions and proposal directories.

\paragraph{Reach.}
A census executable evaluates the theorem's executable premises for every
function exactly as the command line does (Table~\ref{tab:corpora}). They
hold for every PolyBench and library function. Every spec-suite function
outside the theorem fails the height check, because the \texttt{br},
\texttt{br\_if}, \texttt{br\_table}, and \texttt{block} tests deliberately
branch with operands left on the stack. The remaining premises concern the instance, store, and
calling convention. Module validity alone does not imply distinct global
addresses: a module can import the same global twice.
On our earlier compiler-output corpus, the previous whole-function theorems
applied only to one-instruction functions.

\begin{table}[t]
\centering
\caption{Corpora and the theorem's reach. \emph{Entries} counts top-level
function-body entries; a structured instruction counts once. \emph{Covered}
functions satisfy every executable premise of Theorem~\ref{thm:main};
\emph{with calls} counts the covered functions that contain a call.}
\label{tab:corpora}
\tablesetup
\begin{tabular}{@{}l@{\quad}r@{\quad}r@{\quad}r@{\quad}r@{\quad}r@{}}
\toprule
\textbf{Corpus} & \textbf{Modules} & \textbf{Functions} & \textbf{Entries} &
\textbf{Covered} & \textbf{With calls}\\
\midrule
PolyBench & \StructuredPolybenchModules & \StructuredPolybenchAllFunctions &
\StructuredPolybenchAllInstructions &
\StructuredPolybenchAllCovered{} (\StructuredPolybenchAllCoveredPercent\%) &
\StructuredPolybenchAllCoveredWithCall\\
\quad application & & \StructuredPolybenchApplicationFunctions &
\StructuredPolybenchApplicationInstructions &
\StructuredPolybenchApplicationCovered{}
(\StructuredPolybenchApplicationCoveredPercent\%) &
\StructuredPolybenchApplicationCoveredWithCall\\
Libraries & \StructuredLibsModules & \StructuredLibsAllFunctions &
\StructuredLibsAllInstructions &
\StructuredLibsAllCovered{} (\StructuredLibsAllCoveredPercent\%) &
\StructuredLibsAllCoveredWithCall\\
Spec suite & \StructuredSpectestModules & \StructuredSpectestAllFunctions &
\StructuredSpectestAllInstructions &
\StructuredSpectestAllCovered{} (\StructuredSpectestAllCoveredPercent\%) &
\StructuredSpectestAllCoveredWithCall\\
\bottomrule
\end{tabular}
\end{table}

\paragraph{Containment.}
The containment checker runs the same SolidWasm interpreter used in the
proof. At an instruction in a module-defined function, it derives a program
point from the label stack. When it can identify a unique CFG node with a
converged state, it checks the executable form of $c\in\gamma(M[n])$.
It validates the numbering against the builder. Ambiguous \texttt{if} arms
are skipped. Table~\ref{tab:containment} counts comparisons performed;
the retained summary does not establish how many observations were skipped
for ambiguity.

\begin{table}[t]
\centering
\caption{Dynamic containment checks. Covered functions satisfy every
executable premise; uncovered ones fail the height check.}
\label{tab:containment}
\tablesetup
\begin{tabular}{@{}l@{\quad}r@{\quad}r@{\quad}r@{\quad}r@{\quad}r@{}}
\toprule
& & & \multicolumn{2}{c}{\textbf{Covered}} & \textbf{Uncovered}\\
\textbf{Workload} & \textbf{Invocations} & \textbf{Steps} & \textbf{checks} &
\textbf{failed} & \textbf{failed / checks}\\
\midrule
Spec suite & \ContainmentSpectestInvocations & \ContainmentSpectestSteps &
\ContainmentSpectestCoveredChecks & \ContainmentSpectestCoveredFailed &
\ContainmentSpectestUncoveredFailed{} / \ContainmentSpectestUncoveredChecks\\
PolyBench & \ContainmentPolybenchInvocations & \ContainmentPolybenchSteps &
\ContainmentPolybenchCoveredChecks & \ContainmentPolybenchCoveredFailed &
\ContainmentPolybenchUncoveredFailed{} / \ContainmentPolybenchUncoveredChecks\\
Libraries & \ContainmentLibsInvocations & \ContainmentLibsSteps &
\ContainmentLibsCoveredChecks & \ContainmentLibsCoveredFailed &
\ContainmentLibsUncoveredFailed{} / \ContainmentLibsUncoveredChecks\\
\bottomrule
\end{tabular}
\end{table}

The spec suite is driven by its own \texttt{assert\_return},
\texttt{assert\_trap}, and \texttt{action} invocations. Starting a WASI
module at \texttt{\_start} reaches an argument-query host call before C
\texttt{main}, and SolidWasm deliberately ends a run at a host call. For
PolyBench, a synthetic driver frame therefore calls
\texttt{\_\_wasi\_init\_tp}, \texttt{\_\_wasm\_call\_ctors}, and then
\texttt{main(0,0)}. The driver itself is not counted; every called
module-defined function is checked. PolyBench prints only when
\texttt{argc > 42}, so all \ContainmentPolybenchInvocations{} runs return
without a host call. The library harnesses run from \texttt{\_start}: \ContainmentLibsHostCallStops{}
stop at their first host call and \ContainmentLibsBudgetExhausted{} exhaust the step budget, after
\ContainmentLibsCoveredChecks{} covered comparisons in total.

Table~\ref{tab:containment} shows no failure in a covered function over
\ContainmentTotalCoveredChecks{} comparisons across the three workloads. The failures in
uncovered functions occur in \ContainmentSpectestUncoveredFailureSites{}
spec-test functions of \texttt{br.wast} and \texttt{br\_table.wast}, all at
operand positions after a branch that discarded values: the first bug of
\S\ref{sec:bugs}, occurring in the official test suite.
These are results of the legacy analyzer to which the theorem applies.
The artifact retains a separate, source-pinned reproduction command for this
experiment; the newer semantic-CFG candidate has its own runner and results.

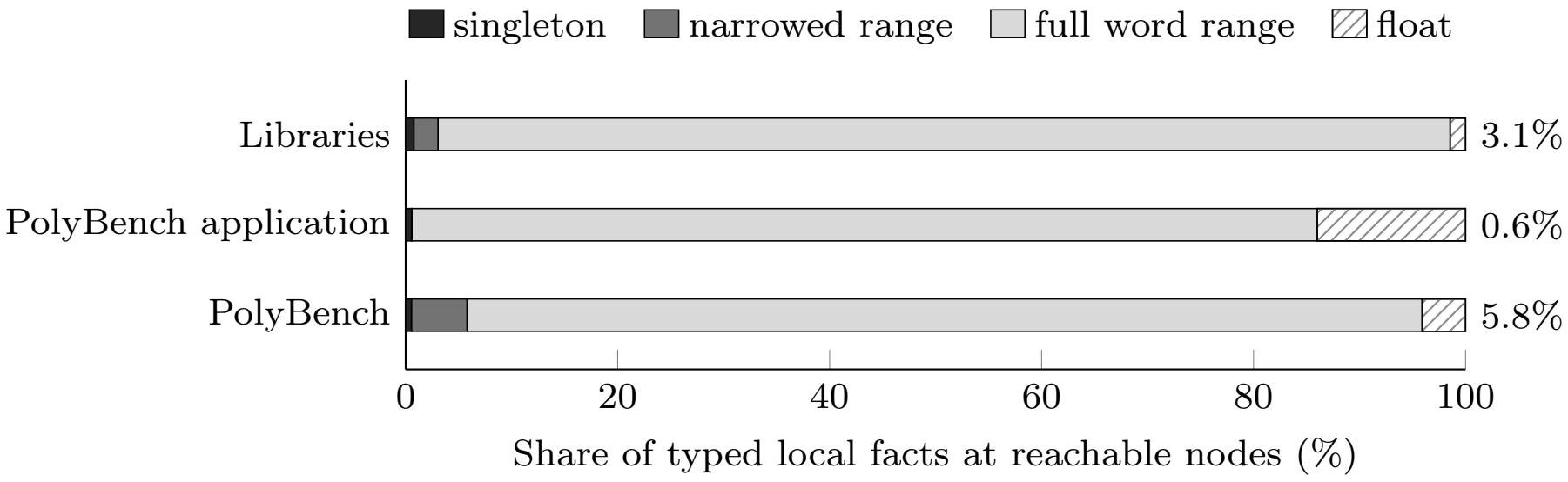
\begin{figure}[t]
\centering
\begin{tikzpicture}
\begin{axis}[
  xbar stacked,
  scale only axis,
  width=0.66\linewidth, height=2.2cm,
  bar width=7pt,
  xmin=0, xmax=100,
  enlarge y limits=0.3,
  symbolic y coords={Libraries,PolyBench application,PolyBench},
  ytick=data,
  y dir=reverse,
  xlabel={Share of typed local facts at reachable nodes (\%)},
  tick label style={font=\figfont},
  label style={font=\figfont},
  legend style={font=\figfont, at={(0.5,1.06)}, anchor=south,
    legend columns=4, draw=none, /tikz/every even column/.append style={column sep=6pt}},
  legend cell align=left,
  axis x line*=bottom, axis y line*=left,
  every axis plot/.append style={draw=black, line width=0.3pt},
  clip=false,
]
\addplot[fill=black!85] coordinates {
  (\StructuredPolybenchAllSingletonPlot,PolyBench)
  (\StructuredPolybenchApplicationSingletonPlot,PolyBench application)
  (\StructuredLibsAllSingletonPlot,Libraries)};
\addplot[fill=black!55] coordinates {
  (\StructuredPolybenchAllNarrowedPlot,PolyBench)
  (\StructuredPolybenchApplicationNarrowedPlot,PolyBench application)
  (\StructuredLibsAllNarrowedPlot,Libraries)};
\addplot[fill=black!15] coordinates {
  (\StructuredPolybenchAllFullWordRangePlot,PolyBench)
  (\StructuredPolybenchApplicationFullWordRangePlot,PolyBench application)
  (\StructuredLibsAllFullWordRangePlot,Libraries)};
\addplot[fill=white, postaction={pattern=north east lines,
    pattern color=black!45}] coordinates {
  (\StructuredPolybenchAllFloatPlot,PolyBench)
  (\StructuredPolybenchApplicationFloatPlot,PolyBench application)
  (\StructuredLibsAllFloatPlot,Libraries)};
\legend{singleton, narrowed range, full word range, float}
\node[font=\figfont, anchor=west] at (axis cs:100,PolyBench)
  {\StructuredPolybenchAllInformativePercent\%};
\node[font=\figfont, anchor=west] at (axis cs:100,PolyBench application)
  {\StructuredPolybenchApplicationInformativePercent\%};
\node[font=\figfont, anchor=west] at (axis cs:100,Libraries)
  {\StructuredLibsAllInformativePercent\%};
\end{axis}
\end{tikzpicture}
\caption{Precision of the \texttt{base} analysis, by the values each local
fact admits. Only the two dark classes exclude any value of the type; their
share is printed beside each bar. No fact is $\bot$. Spec-suite modules are
conformance tests and are not measured.}
\label{fig:precision}
\end{figure}

\paragraph{Precision.}
Precision is not the subject of the theorem, and it is low
(Fig.~\ref{fig:precision}). We classify each typed local fact at a reachable
node in \texttt{base} mode by the set of values its interval admits under
$\gamma_I$, with integer bounds clamped to the word range: $[0,+\infty]$
admits every word, while $[k,+\infty]$ admits $[k,2^w-1]$. Only
\StructuredPolybenchAllInformativePercent\% of PolyBench facts and
\StructuredLibsAllInformativePercent\% of library facts exclude any value of
their type, as a singleton or a narrower integer range. Float facts never do,
because $\gamma_I$ admits every float. Loop counters widen to infinity and
there is no narrowing, and the unsigned interval domain does not track
two's-complement address arithmetic. The theorem holds for every interval
state the solver accepts, so precision work within the interval domain
(narrowing, thresholds) changes only the transfer lemmas it touches. A
relational domain would also need its own concretization and certificate
proofs.

\paragraph{Threats to validity.}
SolidWasm's conformance runs are evidence, not proofs, of the interpreter's
fidelity; they were rerun after the return-arity trap of \S\ref{sec:calls}.
Containment observes one execution per compiled C module: PolyBench uses its
MINI dataset and \texttt{main(0,0)}, bypassing wasi-libc's argument-query and
exit paths, while library runs end at their first host call or at the step
budget. The theorem, rather than these executions, quantifies over all runs
that meet its premises. The C corpora preserve the modules emitted by one
pinned wasi-sdk version, but do not represent every source workload or Wasm
toolchain. Library code is part of PolyBench's counts; we report application
functions separately. The counts include repeated library code and separate
builds of the same source at different optimization levels.

\section{Related Work and Limitations}
\label{sec:related}

Pichardie extracts certified analyzers for Java bytecode
\cite{pichardie2005interpreteur}. Verasco verifies an abstract interpreter
for CompCert's C\#minor. CompCert's semantics-preservation theorem carries
its safety result through to the generated assembly \cite{jourdan2015formally}.
Other mechanized analyses follow program syntax, including Cachera and
Pichardie's denotational interpreter with guided iteration
\cite{cachera2010certified,nipkow2012abstract}, or derive sound abstract
semantics from concrete semantics
\cite{bodin2015certified,keidel2018compositional,darais2016constructive}.
Blazy et al.\ verify a value analysis over a graph-based intermediate
language \cite{blazy2013formal}. In \tool{}, an independent executable
builder constructs the graph. The proof must recover execution's position
from the remaining instructions and runtime labels and relate stack
unwinding to the builder's edges. CompCert relates programs across control-flow representations with
simulation diagrams in which either side may move alone
\cite{leroy2009compcert}; our simulation instead runs the builder itself,
defunctionalized into frames, alongside execution. Checking an analyzer's
result rather than verifying the analyzer is the result-certification
approach \cite{besson2009certified}; \tool{} uses it for the fixpoint, whose
post-fixpoint is checked at run time. The simulation relates this certificate
to successful interpreter steps under the hypotheses of Theorem~\ref{thm:main}.

Wasm has several complementary mechanized developments. Watt mechanized
the type system \cite{watt2018mechanising}; WasmCert mechanizes Wasm~1.0 in
Isabelle and Coq, with a verified interpreter in Isabelle
\cite{watt2021wasmcert}; and Iris-Wasm supports manual, modular
program proofs \cite{rao2023iriswasm}. They provide stronger concrete or
program-logic guarantees, but not \tool{}'s automated abstract fixpoint over an
executable CFG.

The closest automatic analysis, WAPPLER, encodes Wasm 1.0 semantics as Horn
clauses and proves sound reachability \cite{wappler2024}. Wanilla lifts
WAPPLER's value-sensitive reachability to a
sound noninterference analysis \cite{wanilla2025}. Their
published soundness arguments, however, do not provide a proof-assistant-checked
correspondence from an executable analyzer's graph and fixpoint result to
concrete execution. A recent CHC verifier handles an idealized Wasm subset,
indirect calls, and panic-handler summaries, but explicitly leaves soundness and
completeness of its reduction as a conjecture \cite{yagi2026chc}. These systems
solve reachability, noninterference, or assertion-safety queries; \tool{} instead
isolates the narrower implementation-verification problem of kernel-checking a
chain from concrete execution through the CFG to the post-fixpoint.

Other direct Wasm analysis includes the Wassail CFG and slicing toolkit
\cite{wassail}, and Wasmati's code-property-graph scanning
\cite{wasm-tool-2}. Wasabi inserts callbacks for dynamic analysis
\cite{wasabi}; it observes executed behavior rather than computing a static
post-fixpoint. Table~\ref{tab:related} summarizes the comparison.

\begin{table}[t]
\centering
\caption{Related systems. \emph{Static} marks an automatic static analysis of
whole programs that needs no per-program proof; a dash marks a system that is
not an analysis. \emph{Soundness evidence} is what each system publishes for
its results; of the analyzers, only Verasco and \tool{} machine-check that
evidence against the executable analyzer.}
\label{tab:related}
\tablesetup
\begin{tabular}{@{}l@{\quad}l@{\quad}c@{\quad}l@{}}
\toprule
\textbf{System} & \textbf{Kind} & \textbf{Static} & \textbf{Soundness evidence} \\
\midrule
Verasco~\cite{jourdan2015formally} & C analyzer & yes & machine-checked on C\#minor \\
WasmCert~\cite{watt2021wasmcert} & interpreter & --- & machine-checked interpreter \\
Iris-Wasm~\cite{rao2023iriswasm} & program logic & no & manual machine-checked proofs \\
WAPPLER~\cite{wappler2024} & reachability & yes & proved Horn-clause encoding \\
Wanilla~\cite{wanilla2025} & noninterference & yes & proved reduction to reachability \\
CHC verifier~\cite{yagi2026chc} & assertion safety & yes & CHC reduction conjectured \\
Wassail~\cite{wassail} & CFG, slicing & yes & none mechanized \\
Wasmati~\cite{wasm-tool-2} & CPG scanner & yes & none mechanized \\
Wasabi~\cite{wasabi} & dynamic analysis & no & observes executed runs only \\
\addlinespace
\tool{} & interval analyzer & yes & machine-checked vs.\ its own CFG \\
\bottomrule
\end{tabular}
\end{table}

\paragraph{Limitations and non-claims.}
The theorem trusts the decoder, the validator, and the fidelity of
SolidWasm's interpreter, which conformance testing supports but does not
prove. The legacy analyzer can give unsound results when a branch to an
enclosing structured label discards operands. The height check excludes those
executions. The semantic-CFG candidate uses
edge-specific stack actions, but its conditional certified-step results do
not extend this paper's whole-function theorem. Host functions end a run, so their effects are outside the
theorem. The optional memory and control-flow components are experimental and
not related to execution. No result here establishes precision, vulnerability
detection, or an advantage over another analyzer.

\section{Conclusion}

For Wasm functions that pass three executable checks, Theorem~\ref{thm:main}
relates \tool{}'s converged intervals to SolidWasm execution under explicit
instance, store, and entry-frame assumptions. The proof follows the CFG builder
through nested control and uses step locality to account for calls. It exposed
an operand that the legacy CFG retained after a branch and a global interval
that the call transfer retained after a callee could change the global.

Every function in the PolyBench and library corpora passed the executable
checks. In the pinned legacy experiment, all \ContainmentTotalCoveredChecks{}
comparisons in covered functions passed. Broad coverage still leaves room to
improve precision, particularly for PolyBench application locals. A separate
semantic CFG models the stack action of each branch edge. Extending its
certified-step lemmas to a whole-function result requires constructing their
typed sources along general runs.

\section*{Use of Generative AI}
Claude assisted in drafting parts of the implementation, proofs, evaluation
scripts, figures, and manuscript. OpenAI Codex assisted with checking the
manuscript against the source and revising the text. The author takes full
responsibility for the work.

\section*{Data Availability Statement}
\availabilitystatement

\label{cav-body-end}
\printreferences

\end{document}